\pdfoutput=1

\documentclass[aps,prx,reprint,superscriptaddress,longbibliography,floatfix]{revtex4-2}

\usepackage[T1]{fontenc}
\usepackage[utf8]{inputenc}
\usepackage{amsmath,amssymb}
\usepackage{graphicx}
\usepackage{dcolumn}
\usepackage{bm}
\usepackage[table]{xcolor}
\usepackage[colorlinks=true,allcolors=blue]{hyperref}

\graphicspath{{figures/}}

\begin{document}

\title{Semantic Decision Models Fused with Crystal Graphs for Materials Property Prediction}

\newcommand{\affChem}{Department of Chemistry, Hong Kong University of Science and Technology, Kowloon, Hong Kong 999077, China}
\newcommand{\affIAS}{IAS Center for AI for Scientific Discoveries, Hong Kong University of Science and Technology, Kowloon, Hong Kong 999077, China}
\newcommand{\affCBE}{Department of Chemical and Biological Engineering, Hong Kong University of Science and Technology, Kowloon, Hong Kong 999077, China}

\author{Hiuyu Ting}
\affiliation{\affChem}
\author{Zhilong Song}
\email[Contact author: ]{zhilong@ust.hk}
\affiliation{\affChem}
\affiliation{\affIAS}
\author{Lixue Cheng}
\email[Contact author: ]{lixuecheng@ust.hk}
\affiliation{\affChem}
\affiliation{\affIAS}
\affiliation{\affCBE}

\date{\today}

\begin{abstract}
Accelerating materials discovery requires fast classifiers that combine broad chemical intuition with 3D structural awareness and trustworthy uncertainty estimates. Multimodal and generative large language models (LLMs) bring transferable chemical knowledge, yet they are costly to train, slow to decode, and unreliable when class probabilities must be extracted from free text. Here, we evaluate compact (0.6B--4B) decision models, which bypass text generation to output class probabilities directly, and fuse them with 3D crystal graph neural networks (GNNs). Standalone decision models rival specialized predictors and similarly sized generative LLMs across experimental and crystal benchmarks, while scaling from 2B down to 0.6B parameters cuts median inference latency by $\sim$38\% and single-GPU fine-tuning time by 27--38\%. With 3D structures, lightweight fusion of frozen language and geometric representations surpasses both standalone baselines in accuracy and area under the receiver operating characteristic curve (AUROC) across all six task--model combinations. It also improves temperature-calibrated probability quality, lowering negative log-likelihood by up to 12\% and Brier score by up to 13\% over text alone. Prioritizing the 80\% most confident band-gap candidates cuts misclassifications by 27--28\% relative to standalone models. More broadly, these findings challenge the default reliance on generative LLMs for scientific screening, establishing compact, non-generative multimodal fusion as a fast, trustworthy blueprint for resource-efficient materials discovery.
\end{abstract}

\maketitle

\section{Introduction}
\raggedbottom\AddToHookNext{shipout/after}{\flushbottom}
\begin{figure*}[t]
  \includegraphics[width=0.95\textwidth]{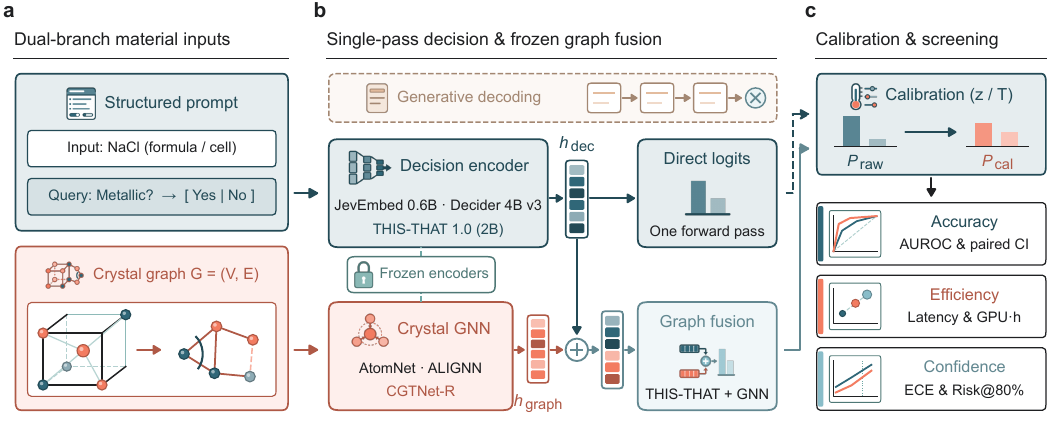}
  \caption{\label{fig:framework}%
  System overview of the proposed framework.
  (a)~Material inputs: a structured decision prompt and a 3D periodic crystal graph $G=(V,E)$.
  (b)~Single-pass decision models (JevEmbed, THIS-THAT, and Decider) map hidden embeddings $h_{\mathrm{dec}}$ to class logits in one forward pass, whereas generative decoding produces tokens sequentially. In graph fusion, frozen decision and crystal GNN embeddings are concatenated ($h_{\mathrm{dec}}\oplus h_{\mathrm{graph}}$) using AtomNet, ALIGNN, or CGTNet-R.
  (c)~Post-hoc temperature scaling ($z/T$) converts raw probabilities $P_{\mathrm{raw}}$ into calibrated probabilities $P_{\mathrm{cal}}$ for standalone (dashed arrow) and fused (solid arrow) outputs, followed by evaluation of accuracy, efficiency, and confidence-based screening. Teal, coral, light blue, and sand denote decision and calibration stages, crystal-graph inputs and GNN branches, frozen graph fusion, and the generative decoding control, respectively.}
\end{figure*}

Exhaustive screening of large materials libraries with density functional theory (DFT) or experimental synthesis is prohibitively slow, making fast property classifiers indispensable front-end filters in discovery pipelines~\cite{R01}. Before atomic coordinates are known, stoichiometry models classify chemical formulas alone~\cite{R11}, but remain blind to polymorphism. Once crystal geometries are resolved, 3D crystal graph neural networks (GNNs) learn structure--property maps directly from periodic bond~\cite{R15} and bond-angle graphs~\cite{R18}, yet lack broad chemical priors when trained from scratch on finite task labels. Neither route alone unites transferable chemical intuition with polymorph-resolving 3D geometry.

Pretrained large language models (LLMs) have begun to bridge this divide by injecting broad chemical priors into materials property prediction. General-purpose LLMs have been fine-tuned for low-data chemistry and materials queries in natural language~\cite{R23}, while encoder-based predictors such as LLM-Prop pair pretrained text representations with task-specific heads over crystal descriptions~\cite{R24}. To incorporate 3D geometry beyond text, multimodal architectures such as MatterChat bridge pretrained interatomic potentials with language backbones~\cite{R25}. Together, these studies show that pretrained language representations and 3D crystal structure carry complementary physical signals.

Treating materials screening as open-ended text generation, however, creates a basic mismatch with high-throughput discovery. Free-text generation incurs slow autoregressive decoding and brittle output parsing on materials benchmarks~\cite{R28}. Restricting a causal LLM to single-step scoring avoids multi-token decoding, yet still relies on hand-crafted candidate-token masks rather than discrete-choice pretraining. Conversely, attaching a task-specific linear head to a text encoder~\cite{R24} discards label semantics and requires fitting a randomly initialized classifier on every dataset. Beyond these interface flaws, text-only prompts struggle to exploit serialized 3D coordinates~\cite{R27}. Most importantly, filtering candidates ahead of costly DFT calculations or synthesis demands well-calibrated class probabilities so that uncertain predictions can be reliably deferred.

Semantic decision models offer a direct alternative by pretraining or adapting language and embedding backbones specifically for discrete option selection~\cite{R31,R32,R33}. Given a material prompt and a property query, they bypass free-text generation to score finite candidate labels in one forward pass, returning normalized class probabilities directly without custom token masks or randomly initialized task heads. Although earlier hybrid pipelines combined general LLM embeddings with graph encoders for deterministic prediction~\cite{R26}, compact decision models and their lightweight fusion with 3D crystal GNNs have not yet been evaluated jointly across accuracy, computational efficiency, and calibrated selective screening.

Here, we benchmark general-domain semantic decision models (0.6B--4B parameters) on experimental composition tasks and pair a 2B decision backbone with three crystal GNN architectures alongside parameter-matched LLM controls on 3D structure benchmarks (Fig.~\ref{fig:framework}). On composition tasks, standalone decision models match dedicated baselines on experimental metallicity while clarifying where sharp multicomponent alloy boundaries still favor continuous stoichiometry descriptors, with scaling from 2B down to 0.6B parameters substantially trimming fine-tuning and inference costs. On 3D crystal tasks, they match or surpass parameter-matched LLM baselines without autoregressive decoding, and lightweight fusion with frozen crystal GNNs consistently improves both classification accuracy and probability calibration across every tested architecture, enabling lower-error candidate screening. Together, these results show that scientific language models need not depend on slow text generation or heavy end-to-end multimodal pretraining to deliver reliable predictions. Instead, pairing direct decision models with frozen 3D crystal graphs establishes an efficient and calibrated foundation for practical materials screening.

\section{Results}

\subsection{Direct decision models capture chemical priors without text generation}
\label{sec:pure}
\begin{figure*}[t]
  \includegraphics[width=\textwidth]{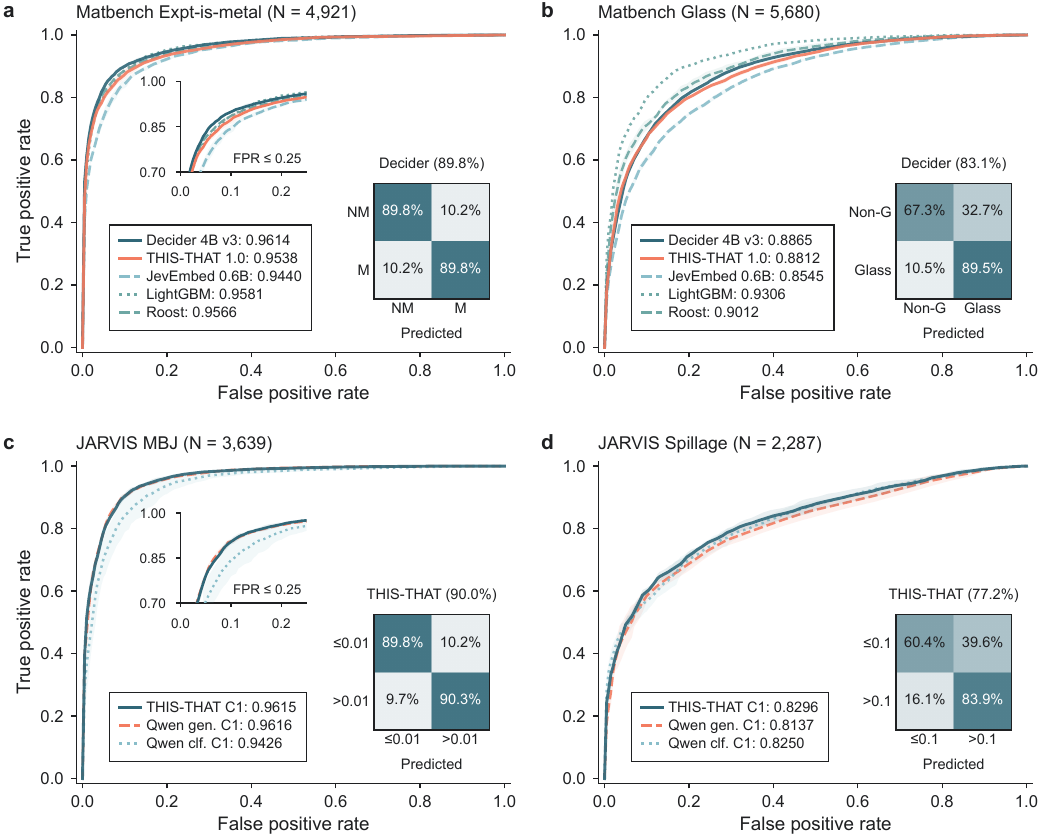}
  \caption{\label{fig:pure}%
  Receiver operating characteristic (ROC) curves and confusion matrices of standalone decision models.
  (a, b)~Five-fold out-of-fold receiver operating characteristic (ROC) curves on Matbench Expt-is-metal and Matbench Glass for Decider, THIS-THAT, JevEmbed, Roost, and LightGBM.
  (c, d)~Test ROC curves on JARVIS MBJ and JARVIS Spillage using unit-cell prompts ($C_1$) for THIS-THAT alongside the linear-head (\texttt{Qwen-clf}) and constrained single-token (\texttt{Qwen-tok}) Qwen controls. Shaded bands denote $\pm 1\sigma$ across three seeds. In-panel legends list the area under the ROC curve (AUROC), and $2\times 2$ row-normalized confusion matrices are shown for Decider in (a, b) and THIS-THAT in (c, d). Insets in (a) and (c) magnify the low false-positive-rate region.}
\end{figure*}
\begin{table*}[t]
  \caption{\label{tab:summary}%
  Classification accuracy, calibrated probability quality, and inference efficiency across composition (five-fold cross-validation, $C_0$) and crystal-structure (cluster holdout, $C_1$) benchmarks (three-seed mean $\pm 1\sigma$). Higher accuracy and AUROC are better, whereas lower NLL, Brier, $\mathrm{ECE}_{15}$, $\mathrm{Risk@80\%}$, latency, and $\mathrm{GPU\cdot h}$ are better. Probability metrics are evaluated after post-hoc temperature scaling on the held-out calibration set. Within each task block, cell shading scales from best (green) through intermediate (yellow) to worst (peach) per column. Parentheses in the latency column report single-GPU fine-tuning time ($\mathrm{GPU\cdot h}$) on composition tasks and throughput (materials/s) on crystal tasks. Full four-decimal values appear in Supplemental Material Secs.~S2 and S3.}
  \scriptsize
  \centering
  \setlength{\tabcolsep}{2.3pt}
  \makeatletter\setlength{\col@sep}{\tabcolsep}\makeatother
  \renewcommand{\arraystretch}{1.20}
  \begin{tabular}{llccccccc}
    \hline\hline
    Task (protocol) & Model\footnotemark[3] & Accuracy (\%) & AUROC & NLL & Brier & $\mathrm{ECE}_{15}$ & $\mathrm{Risk@80\%}$ & Latency $p_{50}$ (ms) \\ \hline
    Expt-is-metal (5-fold) & \textbf{Decider} & \cellcolor[HTML]{DFF2E1}$89.8 \pm 0.1$ & \cellcolor[HTML]{DFF2E1}$\mathbf{0.961} \pm 0.001$ & \cellcolor[HTML]{DFF2E1}$0.258$ & \cellcolor[HTML]{DFF2E1}$0.153$ & \cellcolor[HTML]{FBF1D7}$0.027$ & \cellcolor[HTML]{E4F3DF}$0.047 \pm 0.002$ & \cellcolor[HTML]{FADBD2}$193$ ($0.178$\,h) \\
     & THIS-THAT & \cellcolor[HTML]{FBF5D8}$88.5 \pm 0.6$ & \cellcolor[HTML]{F6F5DA}$0.954 \pm 0.003$ & \cellcolor[HTML]{FBF6D8}$0.282$ & \cellcolor[HTML]{FAF6D8}$0.169$ & \cellcolor[HTML]{FADBD2}$0.031$ & \cellcolor[HTML]{FBF0D7}$0.059 \pm 0.003$ & \cellcolor[HTML]{FBEAD5}$144$ ($0.071$\,h) \\
     & JevEmbed & \cellcolor[HTML]{FADBD2}$87.3 \pm 0.3$ & \cellcolor[HTML]{FADBD2}$0.944 \pm 0.003$ & \cellcolor[HTML]{FADBD2}$0.306$ & \cellcolor[HTML]{FADBD2}$0.186$ & \cellcolor[HTML]{E5F3DF}$0.022$ & \cellcolor[HTML]{FADBD2}$0.068 \pm 0.005$ & \cellcolor[HTML]{F7F5D9}$89.7$ ($0.052$\,h) \\
     & Roost & \cellcolor[HTML]{F3F5DB}$88.9 \pm 0.1$ & \cellcolor[HTML]{ECF4DD}$0.957 \pm 0.001$ & \cellcolor[HTML]{F6F5DA}$0.278$ & \cellcolor[HTML]{F0F4DC}$0.163$ & \cellcolor[HTML]{FAE6D4}$0.029$ & \cellcolor[HTML]{F0F4DC}$0.052 \pm 0.001$ & \cellcolor[HTML]{DFF2E1}$14.0$ ($0.007$\,h) \\
     & LightGBM & \cellcolor[HTML]{EAF4DD}$89.3 \pm 0.0$ & \cellcolor[HTML]{E9F3DE}$0.958 \pm 0.000$ & \cellcolor[HTML]{E4F3E0}$0.262$ & \cellcolor[HTML]{E4F3DF}$0.156$ & \cellcolor[HTML]{DFF2E1}$0.021$ & \cellcolor[HTML]{DFF2E1}$0.045 \pm 0.000$ & \cellcolor[HTML]{F2F3F5}---\footnotemark[1] \\ \hline
    Glass (5-fold) & Decider & \cellcolor[HTML]{FBF1D7}$83.1 \pm 0.1$ & \cellcolor[HTML]{FBF1D7}$0.886 \pm 0.001$ & \cellcolor[HTML]{FBEED6}$0.378$ & \cellcolor[HTML]{FBEFD6}$0.239$ & \cellcolor[HTML]{EEF4DC}$0.025$ & \cellcolor[HTML]{FBF0D7}$0.110 \pm 0.005$ & \cellcolor[HTML]{FADBD2}$194$ ($0.281$\,h) \\
     & THIS-THAT & \cellcolor[HTML]{FAE7D5}$81.8 \pm 0.7$ & \cellcolor[HTML]{FBEED6}$0.881 \pm 0.002$ & \cellcolor[HTML]{FBE9D5}$0.391$ & \cellcolor[HTML]{FAE8D5}$0.251$ & \cellcolor[HTML]{F7F5D9}$0.028$ & \cellcolor[HTML]{FAE6D4}$0.123 \pm 0.004$ & \cellcolor[HTML]{FBEAD5}$144$ ($0.203$\,h) \\
     & JevEmbed & \cellcolor[HTML]{FADBD2}$80.3 \pm 0.4$ & \cellcolor[HTML]{FADBD2}$0.854 \pm 0.002$ & \cellcolor[HTML]{FADBD2}$0.423$ & \cellcolor[HTML]{FADBD2}$0.272$ & \cellcolor[HTML]{FAF6D8}$0.029$ & \cellcolor[HTML]{FADBD2}$0.138 \pm 0.002$ & \cellcolor[HTML]{F7F5D9}$90.0$ ($0.126$\,h) \\
     & Roost & \cellcolor[HTML]{F9F6D9}$83.9 \pm 0.6$ & \cellcolor[HTML]{F5F5DA}$0.901 \pm 0.007$ & \cellcolor[HTML]{FBF2D7}$0.369$ & \cellcolor[HTML]{FBF5D8}$0.228$ & \cellcolor[HTML]{FADBD2}$0.039$ & \cellcolor[HTML]{F7F5D9}$0.097 \pm 0.007$ & \cellcolor[HTML]{DFF2E1}$13.9$ ($0.020$\,h) \\
     & \textbf{LightGBM} & \cellcolor[HTML]{DFF2E1}$87.1 \pm 0.0$ & \cellcolor[HTML]{DFF2E1}$\mathbf{0.931} \pm 0.000$ & \cellcolor[HTML]{DFF2E1}$0.297$ & \cellcolor[HTML]{DFF2E1}$0.182$ & \cellcolor[HTML]{DFF2E1}$0.020$ & \cellcolor[HTML]{DFF2E1}$0.066 \pm 0.000$ & \cellcolor[HTML]{F2F3F5}---\footnotemark[1] \\ \hline
    JARVIS MBJ (cluster) & THIS-THAT & \cellcolor[HTML]{F1F5DB}$90.0 \pm 0.7$ & \cellcolor[HTML]{EDF4DD}$0.962 \pm 0.003$ & \cellcolor[HTML]{F1F5DB}$0.252$ & \cellcolor[HTML]{F2F5DB}$0.150$ & \cellcolor[HTML]{FADBD2}$0.018$ & \cellcolor[HTML]{F2F5DB}$0.046 \pm 0.003$ & \cellcolor[HTML]{F5F5DA}$92.0$ ($10.4$/s) \\
     & Qwen-clf & \cellcolor[HTML]{FADBD2}$87.3 \pm 2.7$ & \cellcolor[HTML]{FAE5D4}$0.943 \pm 0.015$ & \cellcolor[HTML]{FADFD3}$0.307$ & \cellcolor[HTML]{FADDD2}$0.186$ & \cellcolor[HTML]{FBF3D7}$0.014$ & \cellcolor[HTML]{FADBD2}$0.070 \pm 0.024$ & \cellcolor[HTML]{F6F5DA}$94.7$ ($10.2$/s) \\
     & Qwen-tok & \cellcolor[HTML]{F1F5DB}$90.0 \pm 0.4$ & \cellcolor[HTML]{EDF4DD}$0.962 \pm 0.001$ & \cellcolor[HTML]{F1F5DB}$0.252$ & \cellcolor[HTML]{F3F5DB}$0.151$ & \cellcolor[HTML]{E5F3DF}$0.010$ & \cellcolor[HTML]{F6F5DA}$0.049 \pm 0.002$ & \cellcolor[HTML]{F5F5DA}$93.7$ ($10.2$/s) \\
     & Qwen-gen & \cellcolor[HTML]{F0F4DC}$90.1 \pm 0.4$ & \cellcolor[HTML]{EEF4DC}$0.961 \pm 0.001$ & \cellcolor[HTML]{F2F5DB}$0.253$ & \cellcolor[HTML]{F3F5DB}$0.151$ & \cellcolor[HTML]{EBF4DD}$0.011$ & \cellcolor[HTML]{F5F5DA}$0.048 \pm 0.002$ & \cellcolor[HTML]{FADBD2}$222$ ($4.26$/s) \\
     & CGTNet-R & \cellcolor[HTML]{FADFD3}$87.6 \pm 0.1$ & \cellcolor[HTML]{FADBD2}$0.937 \pm 0.002$ & \cellcolor[HTML]{FADBD2}$0.314$ & \cellcolor[HTML]{FADBD2}$0.188$ & \cellcolor[HTML]{FAE1D3}$0.017$ & \cellcolor[HTML]{FADBD2}$0.070 \pm 0.001$ & \cellcolor[HTML]{DFF2E1}$8.74$\footnotemark[2] ($114$/s) \\
     & AtomNet & \cellcolor[HTML]{F5F5DA}$89.7 \pm 0.5$ & \cellcolor[HTML]{F2F5DB}$0.959 \pm 0.004$ & \cellcolor[HTML]{F6F5DA}$0.259$ & \cellcolor[HTML]{F6F5DA}$0.154$ & \cellcolor[HTML]{E5F3DF}$0.010$ & \cellcolor[HTML]{F3F5DA}$0.047 \pm 0.005$ & \cellcolor[HTML]{DFF2E1}$8.94$ ($112$/s) \\
     & ALIGNN & \cellcolor[HTML]{FBF6D8}$89.3 \pm 1.0$ & \cellcolor[HTML]{FBF0D7}$0.950 \pm 0.007$ & \cellcolor[HTML]{FBF0D7}$0.278$ & \cellcolor[HTML]{FBF1D7}$0.165$ & \cellcolor[HTML]{FBEDD6}$0.015$ & \cellcolor[HTML]{FBEED6}$0.057 \pm 0.008$ & \cellcolor[HTML]{E5F3DF}$33.3$ ($29.4$/s) \\
     & THIS-THAT + CGTNet-R & \cellcolor[HTML]{EDF4DC}$90.3 \pm 0.3$ & \cellcolor[HTML]{EBF4DD}$0.963 \pm 0.003$ & \cellcolor[HTML]{EDF4DC}$0.245$ & \cellcolor[HTML]{EEF4DC}$0.146$ & \cellcolor[HTML]{F8F6D9}$0.013$ & \cellcolor[HTML]{EDF4DC}$0.043 \pm 0.004$ & \cellcolor[HTML]{F9F6D9}$106$ ($9.15$/s) \\
     & \textbf{THIS-THAT + AtomNet} & \cellcolor[HTML]{DFF2E1}$91.3 \pm 0.3$ & \cellcolor[HTML]{DFF2E1}$\mathbf{0.970} \pm 0.001$ & \cellcolor[HTML]{DFF2E1}$0.222$ & \cellcolor[HTML]{DFF2E1}$0.131$ & \cellcolor[HTML]{E5F3DF}$0.010$ & \cellcolor[HTML]{DFF2E1}$0.034 \pm 0.001$ & \cellcolor[HTML]{F7F5D9}$99.9$ ($9.61$/s) \\
     & THIS-THAT + ALIGNN & \cellcolor[HTML]{DFF2E1}$91.3 \pm 0.3$ & \cellcolor[HTML]{E1F2E0}$0.969 \pm 0.001$ & \cellcolor[HTML]{E1F2E0}$0.225$ & \cellcolor[HTML]{E0F2E1}$0.132$ & \cellcolor[HTML]{DFF2E1}$0.009$ & \cellcolor[HTML]{E1F2E0}$0.035 \pm 0.003$ & \cellcolor[HTML]{FBF3D7}$126$ ($7.69$/s) \\
     & Qwen-clf + CGTNet-R & \cellcolor[HTML]{FBF5D8}$89.2 \pm 0.6$ & \cellcolor[HTML]{FBF5D8}$0.953 \pm 0.007$ & \cellcolor[HTML]{FBF1D7}$0.276$ & \cellcolor[HTML]{FBF3D7}$0.163$ & \cellcolor[HTML]{FAE7D5}$0.016$ & \cellcolor[HTML]{FBF2D7}$0.055 \pm 0.005$ & \cellcolor[HTML]{F9F6D9}$109$ ($9.03$/s) \\
     & Qwen-clf + AtomNet & \cellcolor[HTML]{E3F3E0}$91.0 \pm 0.5$ & \cellcolor[HTML]{E4F3DF}$0.967 \pm 0.004$ & \cellcolor[HTML]{E6F3DF}$0.233$ & \cellcolor[HTML]{E5F3DF}$0.137$ & \cellcolor[HTML]{E5F3DF}$0.010$ & \cellcolor[HTML]{EBF4DD}$0.042 \pm 0.007$ & \cellcolor[HTML]{F9F6D9}$106$ ($9.25$/s) \\
     & Qwen-clf + ALIGNN & \cellcolor[HTML]{ECF4DD}$90.4 \pm 0.2$ & \cellcolor[HTML]{EBF4DD}$0.963 \pm 0.001$ & \cellcolor[HTML]{EBF4DD}$0.241$ & \cellcolor[HTML]{EBF4DD}$0.143$ & \cellcolor[HTML]{F8F6D9}$0.013$ & \cellcolor[HTML]{E7F3DE}$0.039 \pm 0.005$ & \cellcolor[HTML]{FBF2D7}$131$ ($7.49$/s) \\ \hline
    JARVIS Spillage (cluster) & THIS-THAT & \cellcolor[HTML]{F6F5D9}$77.2 \pm 1.6$ & \cellcolor[HTML]{F7F5D9}$0.830 \pm 0.012$ & \cellcolor[HTML]{FBF6D8}$0.446$ & \cellcolor[HTML]{FBF5D8}$0.298$ & \cellcolor[HTML]{E4F3E0}$0.021$ & \cellcolor[HTML]{FBEDD6}$0.178 \pm 0.015$ & \cellcolor[HTML]{F9F6D9}$97.9$ ($9.95$/s) \\
     & Qwen-clf & \cellcolor[HTML]{FBF5D8}$76.9 \pm 1.0$ & \cellcolor[HTML]{FBF5D8}$0.825 \pm 0.011$ & \cellcolor[HTML]{FBF1D7}$0.452$ & \cellcolor[HTML]{FBF0D7}$0.302$ & \cellcolor[HTML]{FBF2D7}$0.027$ & \cellcolor[HTML]{FBEFD6}$0.176 \pm 0.009$ & \cellcolor[HTML]{F7F5D9}$92.1$ ($10.4$/s) \\
     & Qwen-tok & \cellcolor[HTML]{FADDD2}$75.5 \pm 1.4$ & \cellcolor[HTML]{FBEBD6}$0.814 \pm 0.018$ & \cellcolor[HTML]{FBE9D5}$0.460$ & \cellcolor[HTML]{FAE7D5}$0.309$ & \cellcolor[HTML]{DFF2E1}$0.020$ & \cellcolor[HTML]{FADBD2}$0.192 \pm 0.015$ & \cellcolor[HTML]{FAF6D8}$102$ ($9.60$/s) \\
     & Qwen-gen & \cellcolor[HTML]{FADBD2}$75.4 \pm 1.7$ & \cellcolor[HTML]{FBEBD6}$0.814 \pm 0.018$ & \cellcolor[HTML]{FBEAD5}$0.459$ & \cellcolor[HTML]{FAE8D5}$0.308$ & \cellcolor[HTML]{F6F5DA}$0.025$ & \cellcolor[HTML]{FAE0D3}$0.188 \pm 0.015$ & \cellcolor[HTML]{FADBD2}$201$ ($4.88$/s) \\
     & CGTNet-R & \cellcolor[HTML]{FBECD6}$76.4 \pm 0.1$ & \cellcolor[HTML]{FBEBD6}$0.814 \pm 0.003$ & \cellcolor[HTML]{FBE9D5}$0.460$ & \cellcolor[HTML]{FBE9D5}$0.307$ & \cellcolor[HTML]{DFF2E1}$0.020$ & \cellcolor[HTML]{FBEBD6}$0.179 \pm 0.007$ & \cellcolor[HTML]{DFF2E1}$8.75$\footnotemark[2] ($114$/s) \\
     & AtomNet & \cellcolor[HTML]{FADED3}$75.6 \pm 0.5$ & \cellcolor[HTML]{FADBD2}$0.797 \pm 0.018$ & \cellcolor[HTML]{FADBD2}$0.476$ & \cellcolor[HTML]{FADBD2}$0.318$ & \cellcolor[HTML]{DFF2E1}$0.020$ & \cellcolor[HTML]{FADCD2}$0.191 \pm 0.008$ & \cellcolor[HTML]{DFF2E1}$8.79$ ($112$/s) \\
     & ALIGNN & \cellcolor[HTML]{EAF4DE}$77.9 \pm 1.5$ & \cellcolor[HTML]{F3F5DA}$0.834 \pm 0.012$ & \cellcolor[HTML]{F4F5DA}$0.439$ & \cellcolor[HTML]{F5F5DA}$0.293$ & \cellcolor[HTML]{FBF6D8}$0.026$ & \cellcolor[HTML]{FBF4D8}$0.172 \pm 0.010$ & \cellcolor[HTML]{E6F3DF}$33.4$ ($29.2$/s) \\
     & THIS-THAT + CGTNet-R & \cellcolor[HTML]{F5F5DA}$77.3 \pm 0.9$ & \cellcolor[HTML]{F1F5DB}$0.836 \pm 0.006$ & \cellcolor[HTML]{F8F6D9}$0.443$ & \cellcolor[HTML]{F8F6D9}$0.295$ & \cellcolor[HTML]{E8F3DE}$0.022$ & \cellcolor[HTML]{FAF6D8}$0.170 \pm 0.010$ & \cellcolor[HTML]{FAF6D8}$101$ ($9.53$/s) \\
     & THIS-THAT + AtomNet & \cellcolor[HTML]{F3F5DB}$77.4 \pm 0.8$ & \cellcolor[HTML]{F1F5DB}$0.836 \pm 0.005$ & \cellcolor[HTML]{F5F5DA}$0.440$ & \cellcolor[HTML]{F5F5DA}$0.293$ & \cellcolor[HTML]{EDF4DC}$0.023$ & \cellcolor[HTML]{F6F5D9}$0.167 \pm 0.003$ & \cellcolor[HTML]{FAF6D8}$103$ ($9.39$/s) \\
     & \textbf{THIS-THAT + ALIGNN} & \cellcolor[HTML]{DFF2E1}$78.5 \pm 1.0$ & \cellcolor[HTML]{DFF2E1}$\mathbf{0.855} \pm 0.008$ & \cellcolor[HTML]{DFF2E1}$0.416$ & \cellcolor[HTML]{DFF2E1}$0.277$ & \cellcolor[HTML]{DFF2E1}$0.020$ & \cellcolor[HTML]{DFF2E1}$0.149 \pm 0.009$ & \cellcolor[HTML]{FBF0D7}$128$ ($7.51$/s) \\
     & Qwen-clf + CGTNet-R & \cellcolor[HTML]{F3F5DB}$77.4 \pm 0.9$ & \cellcolor[HTML]{F5F5DA}$0.832 \pm 0.003$ & \cellcolor[HTML]{FBF6D8}$0.446$ & \cellcolor[HTML]{FBF5D8}$0.298$ & \cellcolor[HTML]{FADBD2}$0.032$ & \cellcolor[HTML]{FBF4D8}$0.172 \pm 0.004$ & \cellcolor[HTML]{FBF4D8}$111$ ($8.93$/s) \\
     & Qwen-clf + AtomNet & \cellcolor[HTML]{F5F5DA}$77.3 \pm 0.2$ & \cellcolor[HTML]{F3F5DA}$0.834 \pm 0.004$ & \cellcolor[HTML]{F5F5DA}$0.440$ & \cellcolor[HTML]{F6F5DA}$0.294$ & \cellcolor[HTML]{F6F5DA}$0.025$ & \cellcolor[HTML]{FAF6D8}$0.170 \pm 0.003$ & \cellcolor[HTML]{FBF4D7}$113$ ($8.67$/s) \\
     & Qwen-clf + ALIGNN & \cellcolor[HTML]{DFF2E1}$78.5 \pm 0.4$ & \cellcolor[HTML]{E0F2E1}$0.854 \pm 0.002$ & \cellcolor[HTML]{DFF2E1}$0.416$ & \cellcolor[HTML]{DFF2E1}$0.277$ & \cellcolor[HTML]{FBF2D7}$0.027$ & \cellcolor[HTML]{E2F2E0}$0.151 \pm 0.005$ & \cellcolor[HTML]{FBEDD6}$137$ ($7.22$/s) \\
    \hline\hline
  \end{tabular}
  \footnotetext[1]{CPU gradient-boosted tree baseline (deterministic; GPU timing not applicable).}
  \footnotetext[2]{Standalone CGTNet-R combines two timing hosts; timing host details appear in Supplemental Material Sec.~S3.}
  \footnotetext[3]{\texttt{Qwen-clf}, \texttt{Qwen-tok}, and \texttt{Qwen-gen} denote the Qwen classifier, single-token Qwen, and generative Qwen (LoRA), respectively.}
\end{table*}

To test how far general semantic priors can go without open-ended text generation, we first evaluate standalone decision models on both experimental chemical formulas and 3D crystal descriptions (Figs.~\ref{fig:framework} and \ref{fig:pure}; Table~\ref{tab:summary}; details in Sec.~IV and Supplemental Material~\cite{SM}, Fig.~S1 and Table~S1). On composition benchmarks, we compare three compact decision models (the 0.6B JevEmbed~\cite{R32,R33}, 2B THIS-THAT~\cite{R31}, and 4B Decider~\cite{R65}) against established stoichiometry predictors (LightGBM~\cite{R13} and Roost~\cite{R11}). On 3D crystal benchmarks, namely modified Becke--Johnson band gaps (JARVIS MBJ) and topological spillage (JARVIS Spillage), we benchmark THIS-THAT against parameter-matched 2B Qwen baselines~\cite{R34} using linear classification heads, constrained single-token scoring, and free-text generation. Because THIS-THAT matched or slightly outperformed Decider in preliminary crystal tests at lower single-GPU cost (Supplemental Material Sec.~S4), we use this 2B model as our language backbone across all structure tasks.

Evaluating chemical formulas alone immediately reveals a clear physical boundary between semantic priors and continuous alloy descriptors. On experimental metallicity (Matbench Expt-is-metal; Fig.~\ref{fig:pure}(a), Table~\ref{tab:summary}), Decider reaches a five-fold mean area under the receiver operating characteristic curve (AUROC) of $0.961$, slightly edging out LightGBM ($0.958$) and Roost ($0.957$)~\cite{R11,R13}. On bulk metallic-glass formation (Matbench Glass; Fig.~\ref{fig:pure}(b)), however, the ranking flips: LightGBM ($0.931$) and Roost ($0.901$) lead Decider ($0.886$). Underlying materials chemistry explains this split. Metallicity largely follows periodic-table valence trends that pretrained language models capture naturally~\cite{R12}, whereas glass formation hinges on sharp multicomponent composition thresholds. LightGBM splits directly on continuous 118-element atomic-fraction vectors and Roost pools elemental embeddings over stoichiometry graphs~\cite{R11}, whereas formula-only text forces language models to infer continuous ratios from discrete tokens. Across the three decision models, accuracy scales monotonically with size from JevEmbed (0.6B) to THIS-THAT (2B) to Decider (4B) on both benchmarks, an ordering preserved on the remaining cross-validation folds (Supplemental Material Table~S2).

On 3D crystal benchmarks (Figs.~\ref{fig:pure}(c) and \ref{fig:pure}(d)), where text prompts append macroscopic unit-cell parameters to the formula (view $C_1$ in Table~\ref{tab:summary} and Sec.~IV~A), bypassing text generation cleanly separates decision models from conventional LLM interfaces. On JARVIS Spillage (Fig.~\ref{fig:pure}(d), Table~\ref{tab:summary}), THIS-THAT reaches $0.830$ AUROC, outperforming both single-token Qwen and generative Qwen with low-rank adaptation (LoRA) by $0.016$ AUROC (both 95\% paired intervals strictly above zero). It also sits slightly above the Qwen classifier ($0.825$), within variance across random seeds. On JARVIS MBJ (Fig.~\ref{fig:pure}(c)), THIS-THAT reaches $0.962$ AUROC, beating the Qwen classifier by $0.019$ AUROC while matching single-token Qwen and generative Qwen (LoRA) (Supplemental Material Table~S2). Here, macroscopic cell parameters already provide enough band-gap signal for token-scoring methods to saturate together, whereas a randomly initialized linear head discards label semantics and exhibits fivefold larger variance across random seeds. Worse still, allowing free-text generation breaks output reliability: $19.3\%$ of LoRA outputs on MBJ deviate from a single-letter answer, and zero-shot chain-of-thought and thinking modes fail to parse on $22.7\%$ to $85.5\%$ of test crystals, collapsing to $0.422$--$0.580$ AUROC (Supplemental Material Sec.~S2 and Table~S3).

Standalone decision models thus classify compositions and crystals competitively without free-text decoding or hand-crafted features~\cite{R11,R12,R24,R30}. Yet macroscopic unit-cell text still omits local atomic coordination and bond angles, leaving pronounced false-positive rates on topological spillage (Fig.~\ref{fig:pure}(d)) and pointing directly to the need for 3D crystal graphs.

\begin{figure*}[t]
  \includegraphics[width=\textwidth]{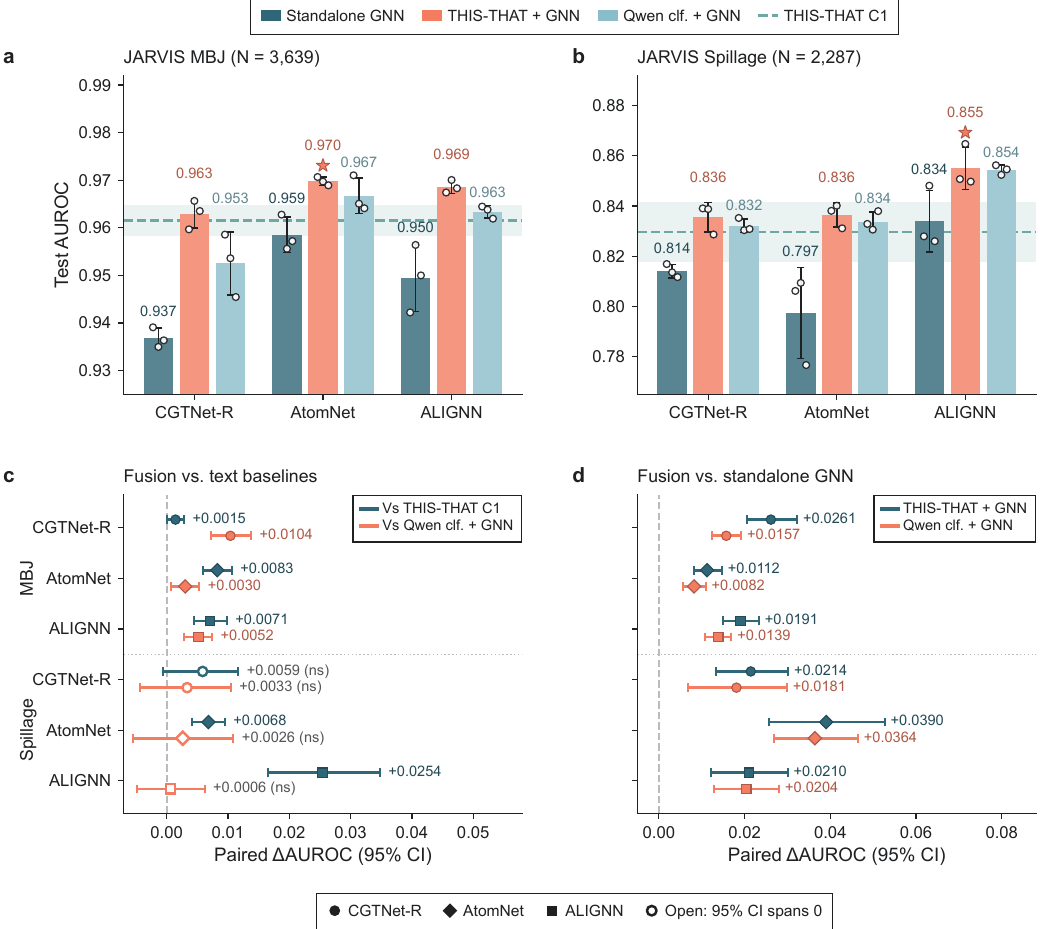}
  \caption{\label{fig:fusion}%
  Crystal-graph fusion performance and paired bootstrap comparisons.
  (a, b)~Test AUROC on JARVIS MBJ and JARVIS Spillage for standalone crystal GNNs (CGTNet-R, AtomNet, and ALIGNN; teal), frozen THIS-THAT fusions (coral), and frozen Qwen linear-classifier fusions (\texttt{Qwen-clf + GNN}; light blue), with all language models using unit-cell prompts ($C_1$). Bars show three-seed means with $\pm 1\sigma$ error bars, open circles mark individual seeds, stars mark the highest mean per dataset, and dashed lines with shaded bands indicate standalone THIS-THAT ($\pm 1\sigma$).
  (c, d)~Paired differences in AUROC with 95\% confidence intervals (CIs) from composition-cluster bootstrap resampling: (c)~THIS-THAT + GNN minus standalone THIS-THAT (teal) and minus Qwen-clf + GNN (coral), and (d)~THIS-THAT + GNN (teal) and Qwen-clf + GNN (coral) minus the matched standalone GNN. Vertical dashed lines mark zero difference; circles, diamonds, and squares denote CGTNet-R, AtomNet, and ALIGNN, and open markers denote intervals spanning zero.}
\end{figure*}

\subsection{Frozen graph fusion unites chemical semantics with 3D crystal geometry}
\label{sec:fusion}

Combining frozen THIS-THAT embeddings with 3D crystal GNNs (CGTNet-R, AtomNet, or ALIGNN) resolves that geometric blind spot across every tested benchmark (Figs.~\ref{fig:fusion}(a) and \ref{fig:fusion}(b); Table~\ref{tab:summary}). All six fused models surpass both of their unimodal baselines in three-seed mean AUROC and accuracy, and all 18 individual seed runs outperform both standalone models in AUROC.

More remarkably, the size of each gain mirrors the underlying physics of the target property and graph architecture. On JARVIS MBJ (Fig.~\ref{fig:fusion}(a)), fusing THIS-THAT with AtomNet pushes AUROC to $0.970$, gaining $0.008$ over text alone and $0.011$ over standalone AtomNet while raising accuracy by $1.3$ percentage points over text. Fusion with ALIGNN performs nearly identically at $0.969$ AUROC. The largest leap appears on JARVIS Spillage (Fig.~\ref{fig:fusion}(b)), where ALIGNN fusion reaches $0.855$ AUROC. This improves AUROC by $0.025$ over text alone and $0.021$ over standalone ALIGNN, alongside a $1.3$-percentage-point gain in accuracy over text. That improvement over text is nearly four times larger than the gain achieved with distance-only GNNs. Physically, spin--orbit band inversion is governed by crystal symmetry and local coordination angles rather than cell volume or density alone, and ALIGNN supplies those angles explicitly through its bond-angle line graph~\cite{R18}.

Bootstrap significance tests grouped by chemical composition confirm that these gains hold robustly beyond mean scores (Figs.~\ref{fig:fusion}(c) and \ref{fig:fusion}(d); Sec.~IV~E). Relative to each standalone GNN, all six 95\% confidence intervals (CIs) for THIS-THAT + GNN lie strictly above zero; relative to standalone THIS-THAT, five of six CIs exclude zero, with only CGTNet-R fusion on Spillage spanning zero. Applying the exact same frozen fusion to the Qwen classifier likewise improves over both unimodal baselines across all 12 paired comparisons, showing that lightweight text--graph fusion works across language backbones. Even so, THIS-THAT fusions lead Qwen classifier fusions on all six task--GNN pairs. The paired CIs are strictly positive across every MBJ backbone ($+0.003$ to $+0.010$ AUROC, where Qwen-clf + CGTNet-R still trails standalone THIS-THAT), while the gains on Spillage are smaller at $+0.001$ to $+0.003$ AUROC (all 78 paired comparisons appear in Supplemental Material Fig.~S2). Stronger unimodal decision representations therefore translate directly into a higher multimodal ceiling.

Three targeted diagnostic tests confirm that these improvements genuinely come from 3D crystal geometry rather than longer prompts or extra parameters (Sec.~IV~E; Supplemental Material Secs.~S5 and S6). First, adding macroscopic unit-cell descriptors to chemical formulas ($C_0 \to C_1$) lifts THIS-THAT AUROC by $0.010$ on MBJ while leaving Spillage within sampling noise, whereas appending raw fractional atomic coordinates ($C_1 \to C_2$) brings no gain on either benchmark, confirming that language models struggle to interpret serialized 3D coordinates~\cite{R27}. Second, on synthetic pure-geometry crystals ($\alpha=0$), text-only models remain near random chance ($0.50$--$0.51$ AUROC), whereas standalone CGTNet-R and its fused counterpart both reach $0.99$ AUROC. Third, inference-time perturbation tests that zero out the graph embedding $h_{\mathrm{graph}}$ or swap in a mismatched crystal structure degrade fused accuracy whenever labels depend on geometry. One structural challenge remains even after fusion: opposite-label polymorph pairs sharing both reduced formula and unit-cell atom count remain hard for every tested model to separate (Supplemental Material Sec.~S6).

Training-set subsampling further reveals a striking crossover between chemical priors and learned 3D geometry as data availability changes. Using CGTNet-R as a representative graph backbone at $1\%$, $10\%$, and $100\%$ of the training set (Supplemental Material Sec.~S4), we find that pretrained priors shield the language model from overfitting when labels are scarce. With only $1\%$ of the data ($108$ MBJ crystals and $69$ Spillage crystals), standalone THIS-THAT matches both CGTNet-R and fusion on MBJ ($0.797$ AUROC) and leads strongly on Spillage ($0.624$ versus $0.488$ for CGTNet-R and $0.544$ for fusion). Once $10\%$ or $100\%$ of training structures are available, however, learned 3D geometry becomes decisive, and the fused model surpasses both unimodal baselines on both benchmarks.

\subsection{Bypassing text generation eliminates decoding overhead across compute budgets}
\label{sec:efficiency}
\begin{figure*}[t]
  \includegraphics[width=0.95\textwidth]{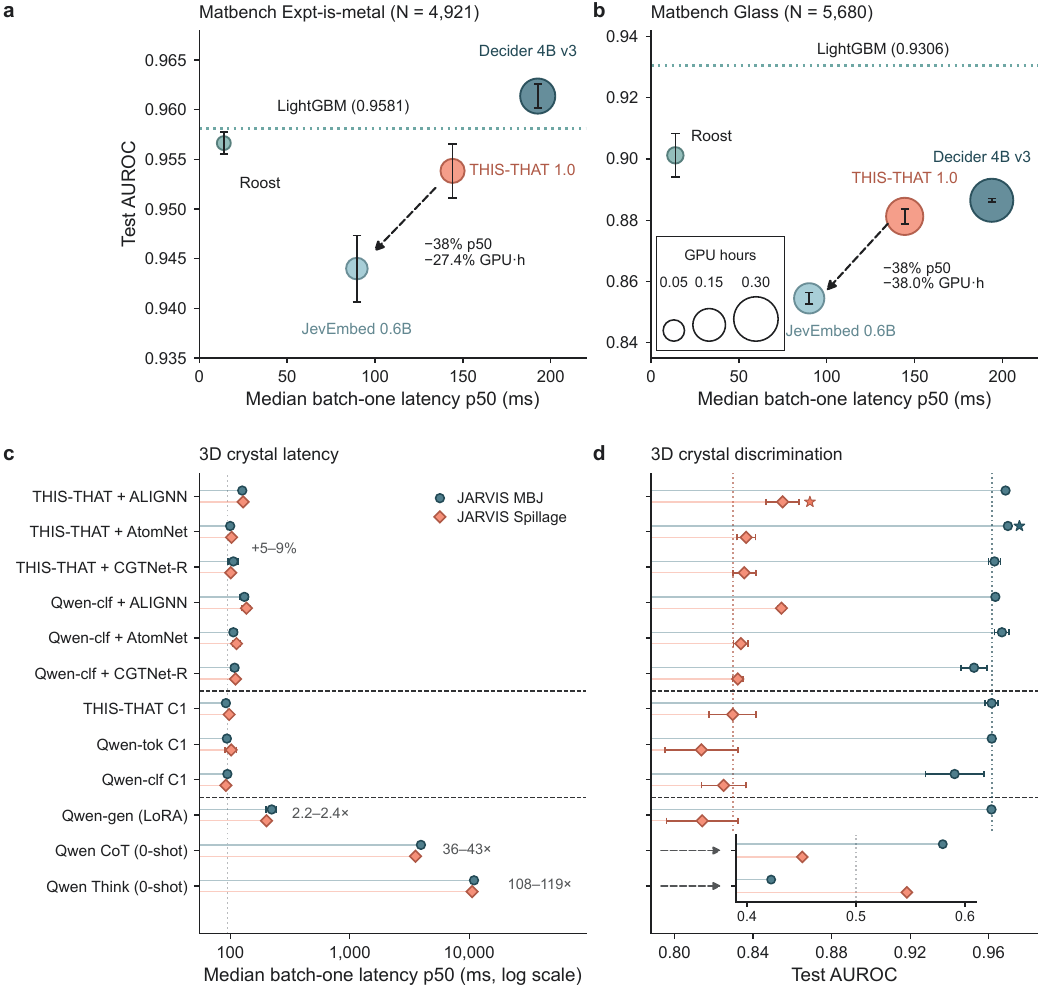}
  \caption{\label{fig:efficiency}%
  Accuracy--efficiency trade-offs across model scales and architectures.
  (a)~Matbench Expt-is-metal: five-fold mean test AUROC ($\pm 1\sigma$ across three seeds) versus median single-sample inference latency ($p_{50}$) for the three decision models and Roost, with bubble area scaled to single-GPU fine-tuning time ($\mathrm{GPU\cdot h}$), a horizontal dotted line for LightGBM, and a dashed arrow marking the step from THIS-THAT to JevEmbed.
  (b)~Matbench Glass: the same quantities and encoding, with the $\mathrm{GPU\cdot h}$ bubble-area scale shown at lower left.
  (c)~3D crystal latency: median single-sample inference latency $p_{50}$ ($\pm 1\sigma$, logarithmic scale) across all 12 language and graph-fusion configurations (unit-cell prompts $C_1$; standalone crystal GNN metrics appear in Table~\ref{tab:summary}) on JARVIS MBJ (teal circles) and JARVIS Spillage (coral diamonds); the vertical dotted line marks standalone THIS-THAT, and right-side labels give latency multiples relative to THIS-THAT.
  (d)~3D crystal discrimination: corresponding three-seed mean test AUROC ($\pm 1\sigma$) across the same 12 rows and visual encoding; color-matched vertical dotted lines mark standalone THIS-THAT, stars mark peak AUROC, and dashed arrows point to the lower $[0.4, 0.6]$ inset showing single-run zero-shot chain-of-thought and thinking AUROCs against the $0.5$ random baseline (gray dotted line). Timing protocols are detailed in Supplemental Material Sec.~S3.}
\end{figure*}

High accuracy is practical for materials discovery only if models remain fast to fine-tune and run at scale. Figure~\ref{fig:efficiency} compares test AUROC and median single-sample inference latency ($p_{50}$) on the composition benchmarks (Figs.~\ref{fig:efficiency}(a) and \ref{fig:efficiency}(b)) and across all 12 language and graph-fusion crystal configurations, including zero-shot decoding modes (Figs.~\ref{fig:efficiency}(c) and \ref{fig:efficiency}(d); timing protocol in Sec.~IV~D). Across both regimes, predictors split cleanly into ultra-fast domain baselines and higher-accuracy multimodal fusions.

On 3D crystal tasks (Figs.~\ref{fig:efficiency}(c) and \ref{fig:efficiency}(d); Table~\ref{tab:summary}), the output interface dominates language-model latency. Single-token Qwen matches THIS-THAT in speed only because both score candidate labels in a single forward pass without autoregressive decoding. Once free-text decoding is turned on, latency rises sharply: even generating roughly two tokens with LoRA more than doubles median per-crystal latency, while zero-shot chain-of-thought and thinking modes slow inference by $36$ to $43$ times and $108$ to $119$ times, respectively (Supplemental Material Sec.~S3). Crucially, attaching a frozen 3D crystal graph to THIS-THAT adds minimal overhead: AtomNet increases median latency over text alone by just $8.6\%$ on MBJ and $4.8\%$ on Spillage (before three-digit rounding in Table~\ref{tab:summary}; Supplemental Material Sec.~S3), whereas ALIGNN adds $31\%$ to $37\%$, with Qwen classifier fusions falling in a similar single-pass range.\looseness=1

Across compute budgets, model choice trades raw speed for peak accuracy. Within the decision-model family on composition tasks (Figs.~\ref{fig:efficiency}(a) and \ref{fig:efficiency}(b); Table~\ref{tab:summary}), scaling down from 2B THIS-THAT to 0.6B JevEmbed cuts median latency by roughly $38\%$ and single-GPU fine-tuning time by $27\%$ to $38\%$, trading $0.010$ to $0.027$ AUROC across the two datasets, while Decider reaches the highest formula accuracy. For massive initial screening, specialized domain models remain the fastest tier. On composition tasks, Roost runs roughly six times faster than JevEmbed with higher AUROC on both datasets, alongside accurate CPU LightGBM. On 3D crystals, standalone AtomNet (already reaching $0.959$ AUROC on MBJ) and CGTNet-R run roughly ten times faster than THIS-THAT, and ALIGNN runs about three times faster (Table~\ref{tab:summary}). Single-pass decision models and their frozen graph fusions therefore strip away the latency penalties of text generation while occupying the high-accuracy tier above fast unimodal baselines.

\begin{figure*}[t]
  \includegraphics[width=0.92\textwidth]{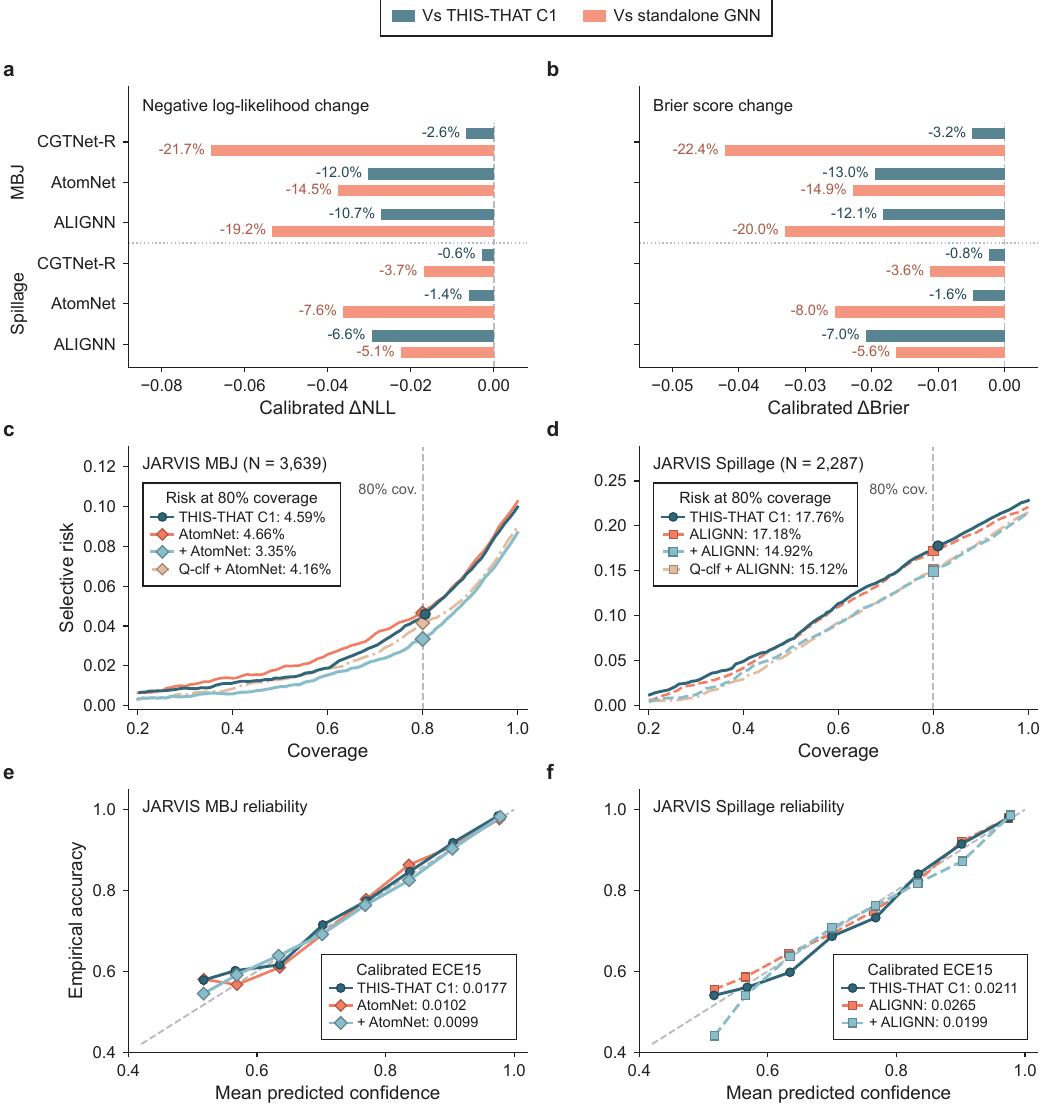}
  \caption{\label{fig:prob}%
  Calibrated probability scores, selective risk, and reliability.
  (a, b)~Three-seed mean changes in calibrated negative log-likelihood ($\Delta\mathrm{NLL}_{\mathrm{cal}}$) and two-class summed Brier score ($\Delta\mathrm{Brier}_{\mathrm{cal}}$) for the six THIS-THAT fusions relative to standalone THIS-THAT (teal) and each matched standalone GNN (coral). Bar-tip labels give relative reductions, and dashed lines mark zero.
  (c, d)~Calibrated risk--coverage curves for standalone THIS-THAT, the matched standalone GNN, THIS-THAT + GNN, and Qwen-clf + GNN (sand dash-dotted) on JARVIS MBJ (AtomNet) and JARVIS Spillage (ALIGNN); markers along the dashed 80\% coverage line indicate $\mathrm{Risk@80\%}$.
  (e, f)~Calibrated 15-bin reliability curves for the same models against the $y=x$ diagonal, with expected calibration errors ($\mathrm{ECE}_{15}$) labeled.}
\end{figure*}

\subsection{Calibrated probabilities enable trustworthy selective screening}
\label{sec:prob}

In practical discovery workflows, accuracy and speed are still not enough: deciding which candidates deserve costly DFT calculations or lab synthesis requires class probabilities that faithfully reflect uncertainty. Across all six crystal-structure combinations, frozen graph fusion improves temperature-calibrated probability quality over both unimodal baselines, reducing negative log-likelihood (NLL) and the two-class Brier score~\cite{R42,R43} (Figs.~\ref{fig:prob}(a) and \ref{fig:prob}(b); Table~\ref{tab:summary}). Relative to text alone, AtomNet fusion reduces calibrated NLL by $12.0\%$ and Brier score by $13.0\%$ on JARVIS MBJ, while ALIGNN fusion lowers them by $6.6\%$ and $7.0\%$ on JARVIS Spillage.

Better probability estimates pay off immediately in confidence-based candidate screening (Figs.~\ref{fig:prob}(c) and \ref{fig:prob}(d))~\cite{R48,R49}. As uncertain predictions are filtered out, classification error falls across every model. Across all six combinations, THIS-THAT + GNN achieves a lower error rate on the top 80\% most confident candidates ($\mathrm{Risk@80\%}$) and a smaller area under the risk--coverage curve (AURC) than either unimodal baseline (Table~\ref{tab:summary}). On JARVIS MBJ, prioritizing the 80\% most confident crystals cuts the error rate from $4.6\%$ with standalone THIS-THAT (and $4.7\%$ with standalone AtomNet) down to $3.4\%$ with the AtomNet fusion, a $27.0\%$ drop relative to text alone alongside a $23.9\%$ reduction in AURC. On JARVIS Spillage, the ALIGNN fusion lowers $\mathrm{Risk@80\%}$ from $17.8\%$ to $14.9\%$, reducing error by $16.0\%$ and AURC by $17.4\%$ (curves for all 13 models appear in Supplemental Material Fig.~S3).

Post-calibration reliability curves confirm that predicted confidence aligns closely with empirical accuracy on JARVIS MBJ (Fig.~\ref{fig:prob}(e)), where all three THIS-THAT fusions and single-token Qwen keep 15-bin expected calibration error ($\mathrm{ECE}_{15}$) low (Table~\ref{tab:summary})~\cite{R41,R44,R45}. On JARVIS Spillage (Fig.~\ref{fig:prob}(f)), the behavior is more nuanced: ALIGNN fusion improves both NLL and $\mathrm{ECE}_{15}$, whereas AtomNet and CGTNet-R fusions improve global NLL and Brier scores while showing slightly higher $\mathrm{ECE}_{15}$ than unimodal baselines (Supplemental Material Table~S4), reflecting how binned calibration error and global probability scores probe complementary aspects of calibration.

Finally, probability quality sharply separates direct decision models from other LLM interfaces in both standalone and fused settings (Table~\ref{tab:summary}). Among standalone text models on JARVIS MBJ, THIS-THAT lowers calibrated NLL from $0.307$ to $0.252$ and $\mathrm{Risk@80\%}$ from $0.070$ to $0.046$ relative to the Qwen classifier, while performing similarly on Spillage; compared with single-token Qwen and generative Qwen (LoRA), THIS-THAT keeps lower $\mathrm{Risk@80\%}$ on both benchmarks and lower NLL on Spillage. In stark contrast, zero-shot chain-of-thought and thinking runs suffer severe calibration collapse, with calibrated NLL near $0.67$ to $0.70$. Under frozen fusion, Qwen classifier fusions also improve calibrated NLL and Brier scores over their unimodal baselines across all 12 comparisons. Across every task--GNN pair, however, THIS-THAT fusions retain lower Brier scores and lower $\mathrm{Risk@80\%}$ than the corresponding Qwen classifier fusions. On MBJ, they also achieve strictly lower calibrated NLL across all three backbones and cut AtomNet fusion $\mathrm{Risk@80\%}$ from $4.2\%$ to $3.4\%$ (Fig.~\ref{fig:prob}(c); Supplemental Material Table~S3).

\section{Conclusions and Future Work}

Taken together, our results show that bypassing open-ended text generation to frame materials classification as a direct single-pass choice resolves key practical bottlenecks of language models in scientific screening~\cite{R31,R32,R33}. In contrast to generative approaches, semantic decision models return normalized class probabilities in one forward pass without custom token masks or output parsers. This design eliminates the cold-start variance of randomly initialized linear heads on JARVIS MBJ and consistently lowers selective screening risk relative to token-level Qwen baselines. Prior language-based pipelines for materials science have spanned fine-tuned generative LLMs~\cite{R23}, encoder-based classifiers such as LLM-Prop~\cite{R24}, end-to-end multimodal architectures such as MatterChat~\cite{R25}, and deterministic LLM--GNN hybrids~\cite{R26,R35}. None of these studies, however, jointly evaluated decision-pretrained models with calibrated selective screening. Because frozen feature fusion improves both THIS-THAT and the Qwen classifier across every tested crystal GNN backbone, it offers an economical route to calibrated text--graph synergy without costly end-to-end multimodal pretraining.

In practice, these accuracy, speed, and calibration trade-offs point toward a tiered workflow for computational materials discovery rather than a single universal model. Dedicated stoichiometry predictors and standalone crystal GNNs remain three to ten times faster and are best suited for rapid initial screening across massive candidate libraries. Standalone semantic decision models earn their compute budget in unified prompt-based workflows and in low-data regimes, where pretrained chemical priors protect against overfitting when only tens to hundreds of labeled crystals are available. For high-value shortlisting ahead of expensive DFT calculations or lab synthesis, frozen graph fusion delivers peak accuracy alongside calibrated class logits that pair naturally with deep ensembles~\cite{R46,R47,R50} and conformal risk control~\cite{R51} to enforce explicit error budgets.

At the same time, our benchmarks raise two mechanistic questions that warrant further study. First, how much of the decision-model advantage comes from the single-pass output interface rather than the discrete-choice pretraining recipe remains an open question. Mechanistically, candidate-token projection in THIS-THAT closely resembles single-token Qwen in one forward pass, which explains both their matched latency and their tie on JARVIS MBJ, while the Qwen classifier also executes in a single pass without token masks. Because THIS-THAT and Qwen (as well as JevEmbed, THIS-THAT, and Decider) differ in both pretraining recipe and model architecture, cleanly isolating the effect of pretraining from the output interface will require controlled ablations on a shared base model. Second, keeping both the language and graph encoders frozen makes fusion lightweight, but it also leaves textual and geometric features uncoupled until the final projection layer. That architectural separation likely contributes to why opposite-label polymorph pairs sharing both reduced formula and unit-cell atom count remain difficult to distinguish, pointing to lightweight cross-modal interaction or selective fine-tuning as promising next directions.

Several methodological considerations also define how these calibrated probabilities should be applied in practice. Single-pass temperature scaling calibrates in-distribution confidence rather than epistemic uncertainty under chemical-space shift~\cite{R46}. Likewise, while formula-grouped splits prevent polymorph leakage between training and test partitions~\cite{R58}, they do not test true extrapolation to unseen chemical families. Our 78 paired bootstrap intervals are reported without multiplicity adjustment, and the CGTNet-R fusion on Spillage remains within sampling noise of text alone. In addition, our low-data subsampling covers only CGTNet-R, and our crystal fusion study is limited to 2B language backbones rather than 4B models or end-to-end multimodal fine-tuning. Extending compact decision models and crystal-graph fusion to multi-class phase stability, joint classification and regression tasks, and out-of-distribution chemical families~\cite{R59,R60} will be essential steps toward reliable, resource-efficient closed-loop materials discovery.

\section{Methods}

\subsection{Tasks, inputs, and data splits}

We evaluate four binary classification tasks spanning chemical compositions and 3D crystal structures~\cite{R04,R05,R06}. Matbench v0.1 supplies two experimental composition datasets in which each entry represents a unique chemical formula~\cite{R06}: Expt-is-metal contains $4921$ entries ($2451$ positive metals, $49.8\%$), and Glass contains $5680$ entries ($4035$ bulk metallic glasses, $71.0\%$). The two 3D crystal benchmarks pair structures from the 2022-12-12 JARVIS-DFT snapshot with binary property labels~\cite{R05}: JARVIS MBJ covers $18\,166$ unique crystals with band gaps above $0.01\,\mathrm{eV}$ labeled positive, while JARVIS Spillage covers $11\,375$ crystals with spin--orbit spillage above $0.1$ labeled positive.

Before encoding, entry IDs, target labels, and source metadata are stripped from every input. Each language prompt combines a material description with a single-line property question and binary candidate labels. Composition tasks use view $C_0$, which lists normalized elemental fractions ordered by atomic number. Crystal tasks include the total unit-cell atom count across all text views and use view $C_1$ by default, appending unit-cell lengths ($a$, $b$, and $c$), cell angles ($\alpha$, $\beta$, and $\gamma$), volume per atom, and mass density to $C_0$. Input-view ablations in Supplemental Material Sec.~S5 additionally evaluate view $C_2$, which appends atomic numbers and wrapped fractional coordinates for every site. Outside language prompts, Roost encodes formulas as stoichiometry graphs, and LightGBM uses 118-element atomic-fraction vectors. Crystal GNNs instead build periodic unit-cell graphs from atomic numbers, fractional coordinates, and lattice vectors: CGTNet-R uses a $6.0\,\text{\AA}$ periodic cutoff, AtomNet builds periodic neighbor graphs, and ALIGNN couples bond graphs with bond-angle line graphs.

All models are trained and evaluated across random seeds $17$, $42$, and $2026$, with deterministic LightGBM yielding identical fits across seeds. Non-overlapping train, validation, calibration, and test partitions prevent data leakage~\cite{R57,R58}. Under the Matbench five-fold cross-validation protocol, each fold holds out $984$--$985$ test compositions on Expt-is-metal and $1136$ on Glass, together with $197$ and $228$ calibration compositions and an inner validation subset for early stopping. Outer fold $0$ guided exploratory composition model selection, and a sensitivity check on the remaining folds 1--4 appears in Supplemental Material Table~S2. On each crystal benchmark, all seeds share one fixed split grouped by reduced chemical formula so that polymorphs remain within the same partition. On JARVIS MBJ, this split assigns $10\,767$ crystals to training, $1890$ to validation, $1870$ to calibration, and $3639$ to testing across $2824$ test clusters ($1665$ positive crystals, $45.8\%$). On JARVIS Spillage, it assigns $6807$ crystals to training, $1153$ to validation, $1128$ to calibration, and $2287$ to testing across $1951$ test clusters ($1634$ positive crystals, $71.4\%$). Prompt templates, class thresholds, and token-budget records are documented in Supplemental Material Secs.~S1 and S5.

\subsection{Decision models, LLM baselines, and graph fusion}

Following the discrete semantic-choice formulation~\cite{R31,R32}, THIS-THAT~\cite{R31} and Decider~\cite{R65} extract the final-position hidden state $h_{\mathrm{dec}}$ in a single forward pass, project $h_{\mathrm{dec}}$ onto candidate-token output embeddings, and apply a restricted softmax to obtain raw class probabilities without upstream temperature scaling. JevEmbed, adapted from Qwen3-Embedding-0.6B~\cite{R33} for semantic choice~\cite{R32}, encodes prompts and candidate labels in a shared 1024-dimensional space and scores classes by cosine similarity. Hugging Face repositories and model versions of all pretrained language models are listed in Supplemental Material Table~S1. Based on preliminary structure-split comparisons conducted prior to the reported composition-group holdout split, 2B THIS-THAT was selected for all crystal-structure and fusion runs, and the 0.6B and 4B checkpoints were not evaluated on the reported crystal test sets.

To isolate the output interface in Sec.~\ref{sec:pure}, we compare THIS-THAT on identical prompts and splits against a parameter-matched 2B Qwen3.5 backbone~\cite{R34}. We evaluate three LLM baselines: a two-class linear head (Qwen classifier, abbreviated \texttt{Qwen-clf} in tables, figures, and fusion labels), constrained single-token scoring (single-token Qwen, \texttt{Qwen-tok}), and free-text generation via \texttt{model.generate()}. Free-text generation includes LoRA fine-tuned short generation [generative Qwen (LoRA), \texttt{Qwen-gen}; capped at \texttt{max\_new\_tokens=16} and stopping at end-of-sequence after $2.0$--$2.4$ mean tokens] alongside zero-shot chain-of-thought (\texttt{free\_cot}, $96$ new tokens) and thinking (\texttt{free\_thinking}, $256$ new tokens) modes. Regular-expression parsing maps every generated output to a class label prior to held-out temperature scaling. Token statistics are listed in Supplemental Material Secs.~S3 and S5.

On composition tasks, Roost models chemical formulas as stoichiometry graphs~\cite{R11}, and LightGBM fits gradient-boosted decision trees on 118-element atomic-fraction vectors~\cite{R13}. On crystal-structure tasks (Sec.~\ref{sec:fusion}), periodic unit-cell graphs are encoded by ALIGNN on bond and bond-angle line graphs~\cite{R18}, by AtomNet~\cite{R20}, and by CGTNet-R~\cite{R19}, an invariant CGTNet implementation with corrected periodic neighbor construction, mean pooling, and a binary classification head. Each standalone GNN maps its pooled graph embedding $h_{\mathrm{graph}}$ through a binary classification head. Frozen feature fusion pairs either THIS-THAT or Qwen classifier with each GNN backbone. In every fused model, both the fine-tuned text model and the matched crystal GNN trained on the same split and seed remain frozen. Branch-specific projection modules combining layer normalization, a linear layer, and a SiLU activation map $h_{\mathrm{dec}}$ and $h_{\mathrm{graph}}$ to 128-dimensional embeddings $\tilde{h}_{\mathrm{dec}}$ and $\tilde{h}_{\mathrm{graph}}$, and a linear head classifies the concatenation $\tilde{h}_{\mathrm{dec}} \oplus \tilde{h}_{\mathrm{graph}}$. Full architectural details appear in Supplemental Material Sec.~S1 and Table~S1.

\subsection{Training, fine-tuning, and model selection}

All neural models train in a single process on one 48\,GB GPU, whereas LightGBM runs on CPU for 500 boosting rounds. Base weights of pretrained language models remain frozen during fine-tuning; only \texttt{bfloat16} low-rank adaptation (LoRA) modules~\cite{R37} and, for the Qwen classifier, the linear head are updated. On composition tasks, the three decision models train for 5 epochs with $3.21\mathrm{M}$, $7.38\mathrm{M}$, and $14.38\mathrm{M}$ trainable parameters for JevEmbed, THIS-THAT, and Decider, respectively, while Roost updates $2.32\mathrm{M}$ parameters for up to 100 epochs. On crystal benchmarks, language and fusion runs use LoRA rank $16$, $\alpha=32$, and dropout $0.05$ at an effective batch size of 32. Standalone crystal GNNs train from scratch for up to 100 epochs, and each frozen fusion head trains for up to 100 epochs with a learning rate of $5\times 10^{-4}$ and an effective batch size of 32. Complete batch-size, gradient-accumulation, and optimizer settings appear in Supplemental Material Table~S1. All neural runs use per-epoch validation early stopping, while LightGBM trains for a fixed 500 boosting rounds. Every model fits a scalar temperature $T>0$ on the held-out calibration split by minimizing NLL. For the low-data learning curves in Sec.~\ref{sec:fusion}, models train on $1\%$, $10\%$, and $100\%$ subsamples of the JARVIS training split across all three seeds and are evaluated on the identical full test sets (at $1\%$, these subsamples contain $108$ MBJ crystals and $69$ Spillage crystals; full curves and hyperparameters appear in Supplemental Material Figs.~S4 and S5 and Sec.~S1).

\subsection{Classification, efficiency, and calibration metrics}

Classification performance is evaluated on raw test outputs using accuracy ($\hat{y}_i=\arg\max_c p_{i,c}$) and AUROC across all 36 main configurations, with balanced accuracy, macro-$F_1$, and area under the precision--recall curve reported alongside them in Supplemental Material Table~S2~\cite{R56}. Five-fold composition scores are averaged equally across folds per seed before computing three-seed means and sample standard deviations, whereas structure runs are summarized directly by their three-seed mean and sample standard deviation.

Training cost is recorded as mean single-GPU fine-tuning time in $\mathrm{GPU\cdot h}$ under the hardware setup in Sec.~IV~C. Inference speed is reported as median single-sample latency ($p_{50}$, in ms), 95th-percentile latency, and throughput (in materials/s). Composition and crystal-structure benchmarks were timed in two separate evaluation pipelines. Crystal tasks were measured at batch size 1 across 1000 test crystals following 20 warmup steps and GPU synchronization. Each timed call includes prompt or graph construction, host-to-device transfer, forward pass, key--value-cached token decoding and regular-expression parsing for generative runs, and temperature calibration, while excluding disk I/O. Hardware hosts and batch settings are detailed in Supplemental Material Sec.~S3 and Table~S5.

Post-hoc temperature scaling rescales logits as $z/T$ over $\ln T\in[-5,5]$ and retains $T=1$ unless calibration NLL improves~\cite{R41}; this monotonic transformation calibrates probabilities without altering class rankings. Predicted probabilities are evaluated before and after calibration via two strictly proper scoring rules~\cite{R42,R43}, $\mathrm{NLL}=-\frac{1}{N}\sum_{i=1}^{N}\ln p_{i,y_i}$ and the two-class summed Brier score $\mathrm{Brier}=\frac{1}{N}\sum_{i=1}^{N}\sum_{c=0}^{1}(p_{i,c}-\mathbb{I}[y_i=c])^2\in[0,2]$, together with the 15-bin expected calibration error $\mathrm{ECE}_{15}=\sum_{b=1}^{15}\frac{n_b}{N}\lvert\mathrm{acc}_b-\mathrm{conf}_b\rvert$~\cite{R44,R45}. Selective screening~\cite{R48,R49} ranks test materials by predicted confidence $q_i=\max_c p_{i,c}$ to compute AURC and $\mathrm{Risk@80\%}$ per seed before averaging across seeds. Aggregation rules appear in Supplemental Material Sec.~S3 and Table~S4.

\subsection{Paired statistical tests and diagnostic analyses}

Paired model comparisons in Sec.~\ref{sec:fusion} use 2000 composition-cluster bootstrap resamples shared across the three seeds~\cite{R52}. Pooled point estimates and $95\%$ CIs spanning the $2.5$th to $97.5$th percentiles are computed for $\Delta\mathrm{AUROC}$, $\Delta\mathrm{Accuracy}$, $\Delta p_{\mathrm{true}}$, and mean total-variation distance across 78 paired comparisons. These comparisons evaluate THIS-THAT + GNN against its unimodal baselines and against Qwen-clf + GNN, evaluate Qwen-clf + GNN against its unimodal baselines, and evaluate THIS-THAT against free-text decoding modes. All CIs are reported separately from standard deviations across random seeds without multiplicity adjustment~\cite{R55}, with full results in Supplemental Material Sec.~S2, Fig.~S2, and Table~S3.

For the diagnostic analyses in Sec.~\ref{sec:fusion}, synthetic crystal datasets contain $5000$ training and $2000$ test structures whose binary labels combine a pairwise interatomic-distance geometry score and a composition score weighted by $\alpha\in\{0, 0.5, 1.0\}$, interpolating from pure geometry ($\alpha=0$) to pure composition ($\alpha=1$). We also run 30 inference-time graph perturbation tests on THIS-THAT + CGTNet-R that zero out $h_{\mathrm{graph}}$ or swap in a mismatched crystal structure. Finally, we evaluate pairwise ranking on opposite-label test polymorphs sharing both reduced formula and unit-cell atom count, as detailed in Supplemental Material Sec.~S6, Fig.~S6, and Table~S6.

\begin{acknowledgments}
We thank HKUST Fok Ying Tung Research Institute and National Supercomputing Center in Guangzhou Nansha Sub-center for computational resources.
This work was supported by the Start-up Fund of the Hong Kong University of Science and Technology.
\end{acknowledgments}

\section*{Author Contributions}
H.T., Z.S., and L.C. conceived and planned the study. H.T. curated the datasets, implemented the model and evaluation pipelines, ran the experiments and statistical analyses, prepared the figures, and wrote the paper. Z.S. defined the research direction, designed the research framework, contributed research ideas and methodological guidance. Z.S. and L.C. supervised the work, reviewed the manuscript structure, assisted with writing, and revised the paper. All authors discussed the results and approved the final manuscript.

\section*{Data Availability}
The JARVIS-DFT and Matbench data used in this study are publicly available~\cite{R05,R06}. The processed classification datasets (including the composition-group splits and the synthetic geometry datasets), the per-material test predictions of all reported runs, the intervention outputs, and the MIT-licensed code used to prepare the data, train and evaluate the models, and compute the paired bootstrap statistics are available at \url{https://github.com/AI4QC/MatDecision}.

\par\vspace*{0.8cm}\makeatletter\@nobreaktrue\makeatother
\section*{Conflicts of Interest}
The authors declare no conflict of interest.

\par\vspace*{0.8cm}\makeatletter\@nobreaktrue\makeatother
\section*{AI Use Disclosure}
A large language model assistant, Gemini 4 Neon, was used to help write data-processing and evaluation scripts, prepare scientific plotting scripts, and polish the language under the authors' supervision.

\nocite{R02,R03,R07,R08,R09,R10,R14,R16,R17,R21,R22,R29,R36,R38,R39,R40,R53,R54}
\bibliography{references}

\end{document}